\documentclass[12pt]{article}
\usepackage{amssymb}
\usepackage{amsfonts}
\usepackage{amsmath}
\usepackage{graphicx}

\usepackage{amssymb,amsmath,amsfonts,bbm}
\usepackage{graphicx}
\usepackage{mathrsfs}
\usepackage{calligra}
\usepackage{multirow}
\usepackage[polish]{babel}     % wybór pakietu polonizującego
\usepackage[OT4]{fontenc}
\usepackage{polski}
\usepackage{subfig}

\numberwithin{equation}{section}

\newcommand{\PMB}[1]{% Poor Man's Bold
\leavevmode
\setbox0=\hbox{#1}%
\kern-0.02em\copy0\kern-\wd0
\kern0.02em\copy0\kern-\wd0
\kern-0.025em\raise0.0167em\box0
\kern-0.025em\raise0.0433em\box0}

\begin{document}
\begin{center}
{\large On weighted Kolmogorov-Smirnov-type tests for  the two-sample problem}\\

\vspace{1cm}

Teresa Ledwina\\
{\it Institute of Mathematics of the Polish Academy of Sciences, Wrocław, Poland\\
ledwina@impan.pl}
\end{center}

\vspace{0.5cm}
\noindent
{\sf Abstract}\\ 

Testing whether two samples come from the same distribution is a fundamental problem in statistics, data science, and machine learning. We consider two unspecified continuous distribution functions on ${\mathbb R}$ and revisit the weighted two-sample test proposed by Canner (1975). We show how Canner's test fits into a class of distribution-free tests based on maxima of the absolute value of a weighted empirical process over selected grids. In simulations, tests in this class have higher empirical power than several standard tests for some alternatives, particularly when the distributions differ in the tails. The same framework provides a graphical way to identify where the two distributions differ and to quantify those differences. We also briefly discuss possible extensions of this class of tests to the multivariate setting.

\vspace{0.5cm}
\noindent
{\sf Keywords:} contrast comparison curve ({\tt CCC}), data interpretation, discretization, distributional difference, multivariate two-sample problem, nonparametric inference, tail differences.\\

\noindent
{\sf 1. Introduction}\\ 

The one-dimensional two-sample problem has been studied for nearly a century. Many procedures have been proposed for different settings. In particular, nonparametric two-sample tests have been extensively studied. They assess whether two samples come from the same distribution without assuming a specific model
for that distribution. Early studies focused on proposing measures of disparity between two samples. Later, as probabilistic and computational tools developed, researchers studied the strengths and weaknesses of existing methods and proposed more reliable procedures. 

The attention some tests have received does not reflect their merits (see the discussion of the Wilcoxon test in Chung and Romano, 2016, pp. 97 ff.). The strengths of other tests have received little attention. We reconsider one such case, the weighted two-sample Kolmogorov–Smirnov test introduced by Canner (1975). We review known results on this procedure and discuss a broader class of tests of this type. The tests discussed below have a simple, intuitive form and are sensitive to a wide range of alternatives. In particular, these tests can have substantially higher power than standard tests against alternatives that differ in the tails. These properties of tests on $\mathbb{R}$ are of interest in their own right. They may also be useful for multivariate inference, given the growing popularity of projection averaging; see Kim et al. (2020), Shi et al. (2026), and Tran and Schreuder (2026) for an introduction and a detailed discussion. This approach compares two multivariate distributions by projecting them onto one-dimensional subspaces and averaging selected statistics computed from the projections. Projection averaging calls for flexible one-dimensional tests because the projected distributions can vary in ways that are difficult to anticipate and decisions are made
automatically. Nonstandard univariate methods may therefore be useful in such applications. See Huang and Song (2026) for an example.

We discuss neither the extensive literature on the two-sample problem nor other nonstandard procedures. We focus on a particular class of nonstandard nonparametric tests and their properties. We cite only studies directly relevant to this discussion.

The structure of the paper is as follows. In the next section, we introduce the notation and describe Mantel’s (1968) proposal to modify the standard two-sample Kolmogorov–Smirnov test. In Section 3 we present Canner’s (1975) test, which incorporates this modification, and review known results on the
test. Section 4.2 shows that Canner's test is a member of a class of tests that has been studied from several perspectives in recent years. Therefore, in Section 4.3 we  summarize some existing findings which throw some light on empirical and asymptotic behavior of these tests. To illustrate some conclusions, Section 5 compares the empirical power of $C_N$ with that of several standard tests. In Section 6, we discuss a possible multivariate extension of $C_N$
and related constructions.\\

\noindent
{\sf 2. The testing problem and the two-sample Kolmogorov-Smirnov test $S_N$}\\

Let ${X}_1,...,{X}_m$ and ${Y}_1,...,{Y}_n$ be two independent random samples of independent   real-valued observations  with continuous cumulative distribution functions (cdfs) $F$ and $G$, respectively. The two-sample problem is  to test the composite null hypothesis 
$$
{\cal H}_0 : F({t})=G({t}),\;\;\mbox{for every \;} {t} \in \mathbb{R}, 
$$
against the composite alternative
$$
{\cal H}_1 : F({t}) \neq G({ t}),\;\;\mbox{for at least one \;} { t} \in \mathbb{R}.
$$
The classical two-sample Smirnov statistic, introduced in 1939, has the form
$$
S_N= \zeta_N \sup_{{t} \in {\mathbb R}} \big|F_m({t})-G_n({ t})\big|,\;\;\mbox{where}\;\;\zeta_N=\sqrt{\frac{mn}{m+n}},
$$
$$
F_m(t)=\frac{1}{m}\sum_{i=1}^m {\bf{1}}{\{{X}_i \leq t\}},\;\;G_n(t)=\frac{1}{n}\sum_{i=1}^n {\bf{1}}{\{{Y}_i \leq t\}}.
$$
Here ${\bf{1}}\{A\}$ denotes the indicator of the set $A$.  Throughout the paper,  $N$  denotes the pair $(m,n)$ when used as a subscript. Otherwise, $N=m+n$. 
$S_N$ is often called the Kolmogorov-Smirnov statistic, and we follow this convention. 

The one- and two-sample Kolmogorov–Smirnov tests are long-established and widely used nonparametric procedures. Some of their limitations were recognized early on. In the two-sample case, Mantel (1968) has discussed some shortcomings of $S_N$ and suggested using Anderson-Darling weighting to address them. 
Related constructions appeared in the literature in subsequent years.\\

\noindent
{\sf 3. Canner's test $C_N$  and some history}\\

Canner (1975) appears to have been the first to act on Mantel’s (1968) suggestion. He considered the following statistic
$$
C_N=\sup_{{ t} \in {\mathbb{R}\; :\; 0 < H_N({ t})<1}}\frac{\zeta_N |F_m({ t})-G_n({ t})|}{\sqrt{H_N({ t})[1-H_N({ t})]}}=
\sup_{t \in \mathbb{R} :\; 0 < H_N(t) < 1}\frac{\zeta_N |F_m(t)-H_N(t)|}{(1-\lambda_N){w(H_N(t))}},
\eqno(1)
$$
where
$$
H_N(t)=\lambda_N F_m(t) + (1-\lambda_N)G_n(t),\;\;\lambda_N=\frac{m}{m+n},\;\;w(u)= \sqrt{u(1-u)},\;\;u \in [0,1].
\eqno(2)
$$
Canner (1975) compared the critical values of $C_N$ with those of its one-sample counterpart and found a substantial difference. The statistic appears to have attracted little attention from practitioners for many years. B\"{u}ning (2001, 2002) later conducted extensive simulations with small samples. In particular,  B\"{u}ning compared several nonparametric tests, including $C_N$, with tests designed to detect changes in location, scale, or both. He evaluated them under location-scale alternatives. In our view, the design of these experiments had limitations and  makes the comparison difficult to interpret. B\"{u}ning (2002, p. 923) concluded that no single test performed best across all the distributions considered. However, the simulations in Ledwina and Wyłupek (2013) give a rather different picture. See Sections 4.3 and 5 for further discussion and evidence. Niederhausen (1981)  provided an algorithm for calculating the critical vales of $C_N$. Mascaliano et al. (2006)  included $C_N$ test in their software tools.  Finner and Gontscharuk (2018) revisited $C_N$, studied its asymptotic distribution under ${\cal H}_0$, and investigated weighted two-sample Kolmogorov-Smirnov-type tests in terms of local levels. Miller and Siegmund (1982) derived a statistic similar to (1). They  compared the two samples by selecting a cut point $t$ and forming a $2 \times 2$ table of the numbers of observations at or below and above it in each sample. The optimal cut point $t$ maximizes the standard chi-square statistic in the table. The resulting statistic has the form
$$
\sup_{{ t} \in {\mathbb{R}\; :\; \epsilon_1 \leq H_N({ t}) \leq \epsilon_2}}\frac{\zeta_N |F_m({ t})-G_n({ t})|}{\sqrt{H_N({ t})[1-H_N({ t})]}}\;\;\mbox{where}\;\;0 < \epsilon_1< \epsilon_2 <1.
\eqno(3)
$$
See also Halpern (1982) for related comments and Lausen and Schumacher (1992) for further development. Doksum and Sievers (1976) also used a statistic of the form (3), with $\epsilon_j=\epsilon_j(N)$ for $j = 1, 2,$ to construct efficient bands for the response function.

We close this section with an alternative formula for $C_N$ and related comments. Note that
$$
C_N= \zeta_N \max_{1 \leq j \leq N-1} \frac{\bigl|F_m(H_N^{-1}(\frac{j}{N}))-G_n(H_N^{-1}(\frac{j}{N}))\bigr|}{\sqrt{\frac{j}{N}(1-\frac{j}{N})}}.
\eqno(4)
$$
The equality in (4) follows from the fact that the weighted process $\{|F_m(t)-G_n(t)|/w(H_N(t)),\;\\t \in \mathbb{R}\}$ is constant between successive jump points of $H_N$, so its supremum over the domain in (1) is attained at a jump point of $H_N$.

In the next section we shall embed $C_N$ into a larger class of tests that has  already been studied from several perspectives. This will help explain the expected and observed behavior of $C_N$.

When discussing asymptotic results, we assume that $\lambda_N \to \lambda$ for some $\lambda \in (0,1)$ as  $m,n \to \infty$.\\

\noindent
{\sf 4. A class of  weighted max-type statistics for comparing two samples}\\

\noindent
{\it 4.1. Reparametrization of the testing problem}\\

Following Behnen (1981), Behnen and Neuhaus (1983), and Ledwina and Wyłupek (2012a,b), we begin by reparametrizing the problem of testing ${\cal H}_0$ against ${\cal H}_1$. We first motivate the choice of the common cdf $H$ used in the reparametrization. Let us consider the following  question: Fix $m$ and $n$ and choose distinct cdfs $F$ and $G$ under the composite alternative ${\cal H}_1$. Which common cdf $H$ under the composite null hypothesis ${\cal H}_0$ minimizes the Kullback–Leibler divergence of the joint law under $(F, G)$ relative to the joint law under $H$? The solution is $H(z)=\lambda_N F(z)+(1-\lambda_N)G(z),\;z \in \mathbb{R}$.  Thus $H$ depends on the sample proportions $m/N$ and $n/N$, where $N=m+n$. Supplementary information gives a justification when $F,\; G,$ and the candidate null distribution $H$ are absolutely continuous with respect to Lebesgue measure.

With the “least favorable” $H$ defined above, we compare $F$ and $G$ by comparing their respective distributions relative to H, i.e. $R_1(p)=F(H^{-1}(p))$ and $R_2(p)=G(H^{-1}(p)), \;p \in (0,1)$. The comparison distributions $R_1$ and $R_2$ always have densities $r_1$ and $r_2$. We test the null hypothesis that these densities are equal almost everywhere on $(0, 1)$, with $H$ as a nuisance parameter. The densities $r_1(p)$ and $r_2(p)$ are called comparison densities and their difference is called the contrast function; see Ledwina and Wyłupek (2012a,b) and Ledwina and Zagdański (2024) for more details and a history of the approach. \\

\noindent
{\it 4.2. Non-orthogonal system of functions and max-type tests for the contrast function}\\

Let $\{\Delta(N)\}$ be a nondecreasing sequence of positive integers satisfying $1 < \Delta(N) \leq N$ for each admissible total sample size $N$. For $j=1,...,\Delta(N)$ chose partition points $\pi_{jN}$ in $[0,1]$ satisfying $0 < \pi_{1N} < \pi_{2N} <...<\pi_{\Delta(N) N} <1$ and set
$$
\ell_{jN}(p)=-\sqrt{\frac{1-\pi_{jN}}{\pi_{jN}}}{\bf{1}}(0 \leq p < \pi_{jN}) +
\sqrt{\frac{\pi_{jN}}{1-\pi_{jN}}}{\bf{1}}(\pi_{jN} \leq p \leq 1),\;\;\;p \in [0,1].
\eqno(5)
$$
Inglot et al. (2019) introduced the system of functions in (5). It generalizes the normalized projections of the Haar functions onto the cone of all nondecreasing functions. Ledwina and Wyłupek (2012b) proposed and studied these projected functions. For the projected Haar functions, given the resolution level $s=s(N)$ and related dimension $D(N)=2^{s(N)+1}-1$, the grid points $\pi_{jN}$ are given by
$$
\pi_{jN}^*=j/[D(N)+1],\;\;j=1,...,D(N).
\eqno(6)
$$

Using the functions $\ell_{jN},\;j=1,...,\Delta(N)$, define a maximum mean divergence between the comparison cdf's $R_1$ and $R_2$  by 
$$
\gamma_N(R_1,R_2)=\max_{1 \leq j \leq \Delta(N)} \Bigl | \int_0^1 \ell_{jN}(p) d[R_1(p)-R_2(p)]\Bigr |=
\max_{1 \leq j \leq \Delta(N)} \Bigl | \int_0^1 \ell_{jN}(p) [r_1(p)-r_2(p)] dp\Bigr |=
$$
$$
\max_{1 \leq j \leq \Delta(N)} \frac{\bigl|F(H^{-1}(\pi_{jN})) -G(H^{-1}(\pi_{j,N}))\bigr|}{\sqrt{\pi_{jN}(1-\pi_{jN})}}.
\eqno(7)
$$
Additionally set
$$
\pi_{jN}^o=j/N,\;\;j=1,...,N-1.
$$
Using the natural empirical counterpart $\hat {\gamma}_N (R_1,R_2)$ of $\gamma_N(R_1,R_2)$ with the grid  points $\pi_{jN}^o$ we obtain from (4)
$$
C_N=\zeta_N \hat {\gamma}_N (R_1,R_2).
$$
Similarly, using the partition in (6) and the corresponding empirical counterpart yields the test statistic
$$
M_N = \zeta_N \hat {\gamma}_N (R_1,R_2)=
\zeta_N \max_{1 \leq j \leq D(N)} \frac{\Bigl | F_m (H_N^{-1} (\pi_{jN}^*))-G_n (H_N^{-1} (\pi_{jN}^*))\Bigr |}{\sqrt{{\pi_{jN}^*}{(1-\pi_{jN}^*)}}},
\eqno(8)
$$
introduced and studied in Ćmiel and Ledwina (2026). Ledwina and Wyłupek (2012a) introduced a one-sided variant of $M_N$ and studied it extensively. See also Ledwina and Wyłupek (2013) and Inglot et al. (2019). In Section 4.3, we draw on these studies to discuss the expected and observed behavior of  $C_N$ and $M_N$.

The index $\gamma_N(R_1,R_2)$ bears some resemblance to the much more general notion of maximum mean discrepancy between two probability measures, which has been studied extensively in recent years; see Gretton et al. (2012) for basic information. Our approach did not originate in work on integral probability metrics and distances between probability measures. It grew out of our earlier work on smooth tests, in which we considered how to model alternatives, interpret the corresponding smooth components, and use these components to detect departures of interest.

Here we conclude with the observation that the system $\{\ell_{jN}\}$, $j=1,...,\Delta(N)$, compares cdfs at selected grid points. It therefore compares cumulative
probabilities, whereas the original Haar system compares cell frequencies. Given the total sample size $N$, this allows for much finer discretization, ensures more stable results, and largely avoids problems caused by small cell counts. These functions are also useful for one-sided comparisons of $F$ and $G$. The grid is refined as the total sample size $N$ increases. This makes the resulting procedures flexible and allows them to adapt to the data at hand. Also, the system makes the test results easier to interpret by providing a principled way to assess where and how the two samples differ. See Section 4.3 for a brief discussion.\\

\noindent
{\it 4.3. Some comments on $C_N$ and $M_N$}

\begin{itemize}

\item Both statistics $C_N$ and $M_N$ are rank statistics and therefore are distribution free under ${\cal H}_0$.

\item To understand the empirical power of the tests based on   $C_N$ and $M_N$,    note that 
$[F_m (H_N^{-1} (p))-G_n (H_N^{-1} (p))]/{\sqrt{p(1-p)}}$ can be interpreted as a locally optimal rank statistic for  detecting a difference in between $F$ and $G$ at the point $H^{-1}(p)$; see Section 2 of Ledwina and Wyłupek (2012a) for some hints.

\item  Before discussing finite-sample and asymptotic results, we outline how $C_N$ and $M_N$ summarize the data. $C_N$ and $M_N$ are $\zeta_N$ times the maxima, over their respective grids, of the absolute value of the empirical counterpart of the following curve
$$
{\tt CCC}(p)=\frac{F(H^{-1}(p))-G(H^{-1}(p))}{\sqrt{p(1-p)}},\;\;p\in (0,1),\;\;H(z)=\lambda_N F(z)+(1-\lambda_N)G(z), 
$$
called the contrast comparison curve. Under ${\cal H}_0$, for each fixed $p \in (0, 1)$, the empirical counterpart of {\tt{CCC}}$(p)$, multiplied by $\zeta_N$, converges in distribution to $N(0, 1)$. Thus, the empirical ${\tt CCC}$ measures the discrepancy between $F$ and $G$ on the same scale at each $p$. See Ledwina and Zagdański (2024) and Ćmiel and Ledwina (2026) for the definition, properties, and interpretation of the ${\tt CCC}$.
 
Figure 1 shows the contrast comparison curves for two alternatives from the simulation study in Section 5. Under  $\mathbb{A}_3$, $F$ := Laplace(0, 1) and $G$ := Laplace(0.4, 1.6). Under $\mathbb{A}_{16}$, $F$ := N(1.7, 1.7) and $G$ := Gamma(1.7, 1).

\begin{center}

\begin{figure}[h!]
\subfloat{ \hspace{2.2cm}
\includegraphics[trim = 0mm 0mm 0mm 0mm, clip, scale=0.063]{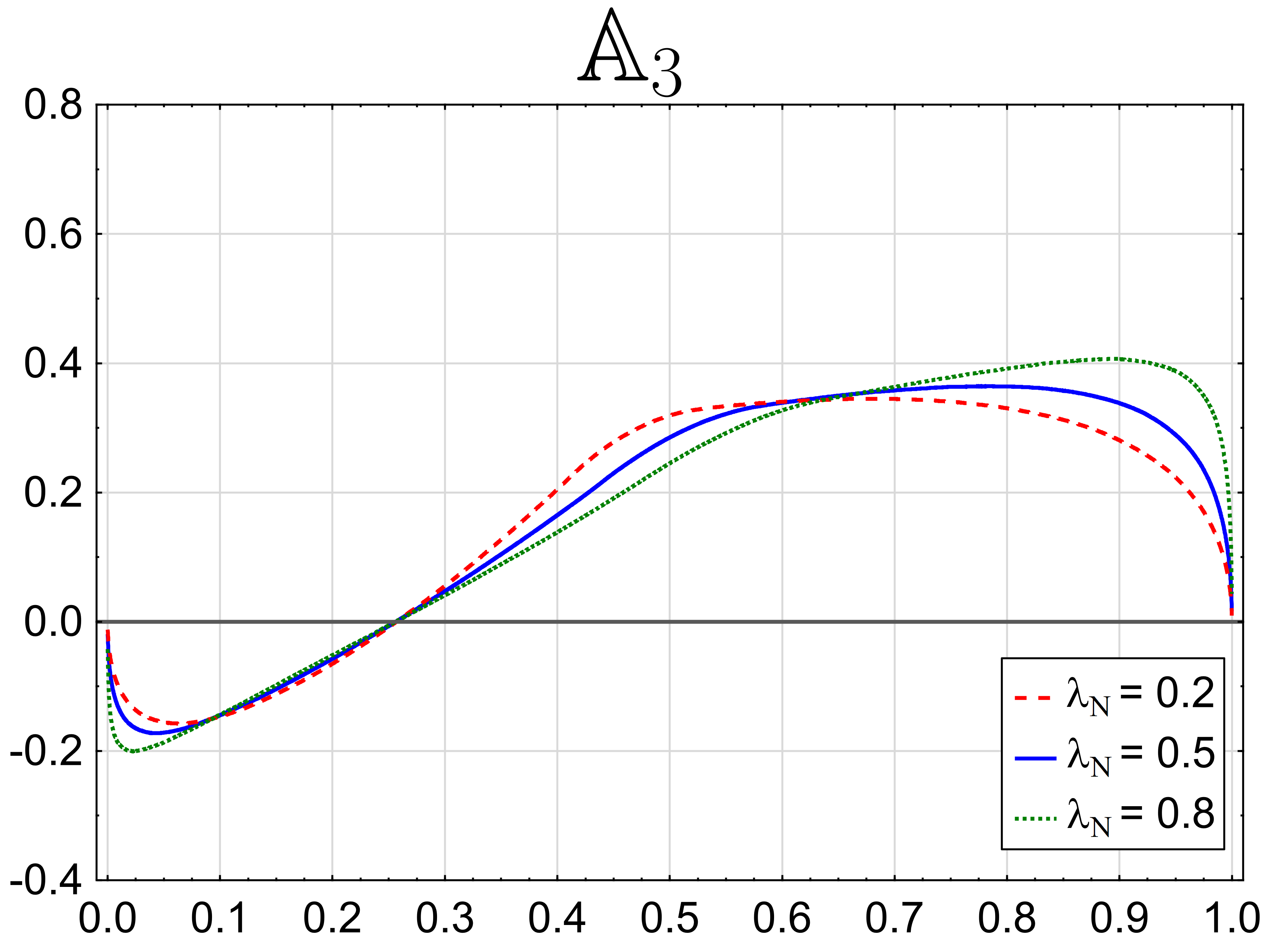}}
\subfloat{
\includegraphics[trim = 0mm 0mm 0mm 0mm, clip, scale=0.063]{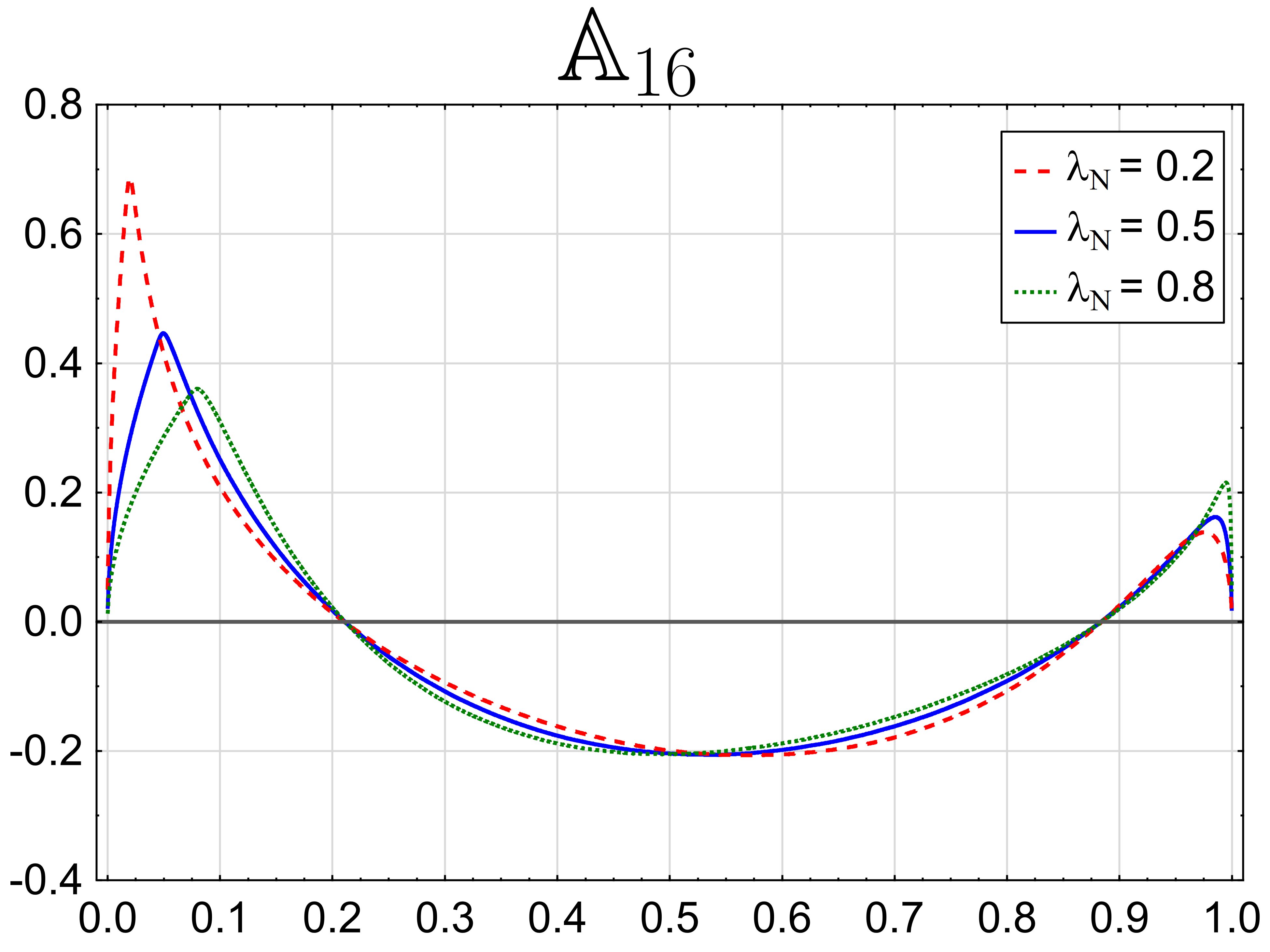}}
\end{figure}
\end{center}
\noindent
{\sf Figure 1}. Contrast comparison curves as functions of $p$ under alternatives $\mathbb{A}_3$ and $\mathbb{A}_{16}$, for $\lambda_N= 0.2, 0.5$, and $0.8$.

Figure 1 shows how the shape of the curve depends on $\lambda_N$. The curve compares the relative allocation of probability mass on a normalized scale rather than comparing $F$ and $G$ directly. These curves illustrate expected patterns in the allocation of probability mass. They do not give precise predictions of the empirical power of  $C_N$ or $M_N$.

\item  We would expect  $C_N$ and  $M_N$ to have similar empirical power when $D(N)$ is reasonably large, the sample sizes do not differ greatly, and the alternatives are not overly complex; see  Ledwina and Wyłupek (2013) for evidence of this pattern for the one-sided versions of both tests. Table 2 in Section 5
shows a similar pattern for the two-sided tests when $\lambda_N=0.5$. A variety of patterns of allocation of probability masses are taken into account in this illustrative study.

Figures 1–4 of Inglot et al. (2019) cover the cases $\lambda_N =0.1, 0.2,...,0.9$ and illustrate exceptions in some extreme cases. That study concerns the one-sided two-sample problem. Inglot et al. (2019) compare two related one-sided statistics. $T_N^{\star}$ uses a dyadic grid with $s(N)=\lfloor \log_2 N\rfloor-1$, see (6).  $T_N^o$ uses points $j/(N + 1)$ with $1+\lfloor{\sqrt N}\rfloor \leq j \leq N- \lfloor{\sqrt N}\rfloor$.  Attention has been focused on $\alpha=0.01$, relatively large  total sample sizes $N$, and several levels of the parameter $\lambda_N$. Figures 1–4 show that $T_N^{\star}$ has higher empirical power in some settings, whereas $T_N^o$ has higher empirical power in many others. In general, for $\lambda_N=0.5$ both tests have similar empirical powers. When the sample sizes are highly unbalanced, using the grid that excludes the extreme points yields a noticeable gain in empirical power for most of the alternatives considered.

To examine the effect of sample size imbalance, we compare the simulated critical values and empirical power of $C_N$ and $M_N$ for the two alternatives in Figure 1.
We used 100,000 Monte Carlo (MC) runs under the null hypothesis and 10,000 under the alternatives. For $\lambda_N= 0.2, 0.5$, and 0.8, the simulated critical values of $C_N$ are 3.2567, 3.0317, and 3.2765, respectively. The corresponding values for $M_N$ are 3.2126, 2.9933, and 3.2126. The simulated critical values of $M_N$ are slightly lower than the corresponding values for $C_N$. Some  asymmetry in empirical critical values of $C_N$ for $\lambda_N=0.2$ and $\lambda_N =0.8$ can be explained as a consequence of the shape of the variance function of empirical ${\tt CCC}(p)$ and range of $p$'s under consideration, see Section 18.6 in Ćmiel and Ledwina (2026). For both tests, the simulated critical values are lowest when $\lambda_N=0.5$. Empirical powers under the two alternatives and for the three values of  $\lambda_N$ are collected in Table 1.

\begin{center}
\begin{tabular}{|c|c|c|}
\hline
Alternative                 &  $\mathbb{A}_3$                       & $\mathbb{A}_{16}$ \\
\hline
$\lambda_N$                 &	 0.2\ \ 0.5\ \ 0.8 	         &  0.2\ \ 0.5\ \ 0.8   \\ 
  
\hline
Empirical power of $C_N$    &	 26\ \ \ 76\ \ \ 68          &  84\ \ \ 84\ \ \ 19  \\
Empirical power of $M_N$    &	 27\ \ \ 75\ \ \ 68          &  95\ \ \ 75\ \ 18   \\ 

\hline

\end{tabular}
\end{center}

\noindent
{\sf Table 1}. Empirical power $(\%)$ of $C_N$ and $M_N$ under alternatives ${\mathbb A}_{3}$ and ${\mathbb A}_{16}$ for three values of $\lambda_N$. Here $N=200$ and  $\alpha=0.05$. For $M_N,  D(N)=127$.\\

Under $\mathbb{A}_{16}$ and $\lambda_N =0.2$, estimated power is higher for  $M_N$  than for $C_N$ ($95\%$ versus $84\%$). Under $\mathbb{A}_{16}$ and $\lambda_N =0.5$, $C_N$ has higher estimated power (84$\%$ versus 75$\%$).

\item  Ledwina and Wyłupek (2012a) report an extensive simulation study of the one-sided version of $M_N$. The comparison included the integral Anderson–Darling statistic, the unweighted Kolmogorov–Smirnov test, and the Wasserstein distance of order one between the empirical ordinal dominance curve (ODC) and the uniform cdf on [0, 1]. The study examined both balanced $\lambda_N=0.5$ and unbalanced $\lambda_N \neq 0.5$ sample sizes at the significance level $\alpha = 0.01$. The authors present the alternatives and the corresponding empirical power graphically. With both balanced and unbalanced sample sizes, the one-sided version of $M_N$ appeared to be competitive with the classical tests.

\item Inglot et al. (2019) provided theoretical support for the findings of Ledwina and Wyłupek (2012a). They derived and discussed the intermediate efficiency of the one-sided version of $M_N$ relative to the one-sided unweighted Kolmogorov–Smirnov test. In particular, under the assumptions of Theorem 3.5 of Inglot et al. (2019), the intermediate efficiency of the weighted version relative to the unweighted version is at least 1. In many of the cases considered, it is substantially greater than 1. 

In most of our previous work on one- and two-sided versions of $M_N$, we used the largest admissible dimension $D(N)$ not exceeding $N$, both in power simulations and in analyses of real data. The theoretical results were obtained under stronger restrictions on $D(N)$, typically $D(N) =o(N)$. The statistic $C_N$ has not yet been studied in comparable detail.

\item Ledwina and Zagdański (2024) and Ćmiel and Ledwina (2026) used the empirical {\tt CCC} evaluated on a grid to construct local acceptance regions. A bar plot displays the values on the grid. The regions help identify and assess significant differences between the distributions. The same construction applies directly to the equally spaced grid points $j/N,\; j = 1,..., N-1$, used for $C_N$. The framework provides a clear visualization of the data and helps readers
understand and quantify differences between the two samples. For an illustration see Section 18.3.4 in Ćmiel and Ledwina (2026). \\

\end{itemize}

\noindent
{\sf 5. Empirical power of selected two-sample tests}\\

This section illustrates how the behavior of $C_N$ and $M_N$ differs qualitatively from that of commonly used nonparametric two-sample tests. $C_N$ and $M_N$ behave much like the nonstandard distribution-free two-sample tests introduced by Janic-Wróblewska and Ledwina (2000) and extended by Wyłupek (2010) and by Ledwina and Wyłupek (2012a). The nonstandard tests have empirical power comparable to that of the standard tests in settings where the latter perform well. In many other settings of practical importance, the nonstandard tests have considerably greater power. We follow the simulation design of Ćmiel and Ledwina (2026), who selected 18 alternatives to represent different ways in which $F$ and $G$ allocate probability mass. In Table 2, $F/G$ denotes the ordered pair $(F, G)$ defining each alternative. Figure 18.2 of Ćmiel and Ledwina (2026) shows the corresponding contrast comparison curves for $\lambda_N=0.5$. We estimated power from 10,000 Monte Carlo runs with $\lambda_N=0.5$, $m=n=100$, and $\alpha=0.05$. For $M_N$ we set $D(N)=127.$ We compare $C_N$ and $M_N$ with $S_N$ and three widely used integral-type statistics:
\begin{itemize}
\item Cram\'er-von Mises test introduced by Anderson (1962)
$$
V_N=\zeta_N \Bigl\{\int_{\mathbb{R}} [F_m(t)-G_n(t)]^2 dH_N(t)\Bigr\}^{1/2},
$$
\item integral Anderson-Darling test proposed by Pettitt (1976)
$$
I_N=\zeta_N \Bigl\{\int_{t: 0 < H_N(t) < 1} \frac{[F_m(t)-G_n(t)]^2}{{H_N(t)[1-H_N(t)]}} dH_N(t)\Bigr\}^{1/2},
$$
\item the Wasserstein distance of order two between the empirical ODC and the uniform cdf on
$[0, 1]$, as discussed by Ramdas et al. (2017)
$$
W_N=\zeta_N \Bigl\{\int_0^1 [G_n(F_m^{-1}(u)) -u]^2du\Bigr\}^{1/2}.
$$
\end{itemize}
We use several standard cdfs to define the alternatives. Most of the notation is standard. We explain the less familiar cases below. For X with distribution $LN(\mu,\sigma)$, $\log X$ is normally distributed with mean $\mu$ and standard deviation $\sigma$. Fan($\theta)$ stands for the local departure model proposed in Fan (1996). Anderson$(\theta)$ denotes the kurtotic distribution generated as $X|X|^{\theta},\;X \sim N(0,1),\;\theta \geq 0$; see Anderson (1994). Lehmann$(\theta)$ denotes the distribution with cdf $[\Phi(x)]^{\theta}$ for $\theta > 0,$ where $\Phi$ is the standard normal cdf. Subbotin($\gamma$) denotes the symmetric Subbotin distribution function with density $c(\gamma)\exp\{-|x|^{\gamma}/\gamma\}$. $LNC(\sigma_1,\sigma_2)$ denotes the two-piece log-normal distribution introduced in Ledwina and Wyłupek (2012a). Finally, Mason-Schuenemeyer$(\beta,\theta)$ stands for the tail distribution family defined in Mason and Schuenemeyer (1983). 

Taken together, Table 2 and Figure 18.2 of Ćmiel and Ledwina (2026) indicate that power is relatively high for all the tests when substantial differences between $F $ and $G$ are confined to the central quantiles of $H$ (alternatives ${\mathbb A}_1 - {\mathbb A}_6$ and ${\mathbb A}_8$). For the remaining alternatives (${\mathbb A}_7$, and ${\mathbb A}_9 - {\mathbb A}_{18}$), the power of the competing tests generally decreases as the corresponding {\tt CCC}s show the main differences between $F$ and $G$ moving closer to either end of the probability scale. Of the four comparison tests, $I_N$ has the highest mean empirical power across the 18 alternatives $(57\%)$. Its power also declines less sharply overall than that of $S_N$, $V_N$, and $W_N$ towards the end of the list. Although $M_N$ evaluates the discrepancy at 127 grid points and  $C_N$ at 199, the two tests have similar empirical power. For the last four alternatives ($\mathbb{A}_{15}-\mathbb{A}_{18}$), the estimated power of $M_N$ is 3–9 percentage points lower than that of $C_N$.\\

{\small
\begin{center}
\begin{tabular}{c l c c c c c c c}
\hline
\\
  Alternative       & Distribution pair                                  &${C_N}$&${M_N}$&${S_N}$& ${I_N}$ &${V_N}$&${W_N}$ \\
\\
\hline
\\
$\mathbb{A}_1$    &$N(0,1)/N(0.45,1)$                                    & 76   &	 76  &77     &   86     &   85   &88  \\ 
$\mathbb{A}_2$    &$\mathrm{Pareto}(1)/\mathrm{Pareto}(1.6)$             & 78   &  77  &72     &   84     &   81   &77  \\ 
$\mathbb{A}_3$    &$\mathrm{Laplace}(0,1)/\mathrm{Laplace}(0.4,1.6)$     & 76   &  75  &66     &   79     &   71   &73  \\ 
$\mathbb{A}_4$    &$U[0,1]/[(0.58)U[0,1]+(0.42)\mathrm{Beta}(50,50)]$    & 77   &  78  &80     &   80     &   79   &78  \\ 
$\mathbb{A}_5$    &$LN(0.92,0.5)/LN(1.08,0.4)$                           & 75   &  77  &67     &   77     &   73   &76  \\
$\mathbb{A}_6$    &$N(0,1)/[(0.6)N(-0.9,0.37)+(0.4)N(1,0.7)]$            & 76   &  76  &82     &   73     &   74   &73  \\ 
$\mathbb{A}_7$    &$N(0,1)/N(0,1.55)$                                    & 77   &  75  &35     &   69     &   40   &39  \\ 
$\mathbb{A}_8$    &$\mathrm{Fan}(0.66)/U(-1,1)$                          & 74   &  75  &81     &   63     &   70   &68  \\ 
$\mathbb{A}_9$    &$N(0,1)/\mathrm{Anderson}(1.5)$                       & 80   &  77  &52     &   61     &   41   &40  \\ 
$\mathbb{A}_{10}$ &$[(0.52)N(0.4,1)+(0.48)\chi^2_1]/N(0.4,1)$            & 80   &  79  &69     &   59     &   42   &36  \\
$\mathbb{A}_{11}$ &$N(0,1)/[(0.8)N(0,1)+(0.2)\mathrm{Lehmann}(0.16)]$    & 77   &  75  &38     &   57     &   44   &39  \\ 
$\mathbb{A}_{12}$ &$LN(0,1)/LNC(1,1.8)$                                  & 80   &  77  &37     &   52     &   32   &35  \\ 
$\mathbb{A}_{13}$ &$\mathrm{Lehmann}(1.2)/\mathrm{Subbotin}(8)$          & 78   &  75  &20     &   41     &   28   &23  \\ 
$\mathbb{A}_{14}$ &$N(0,1)/[(0.35)N(0,1)+(0.65)\mathrm{Cauchy}(0,1)]$    & 78   &  75  &11     &   38     &   13   &14  \\ 
$\mathbb{A}_{15}$ &$\mathrm{Exp}(1)/[\mathrm{Exp}(1)+0.11]$              & 82   &  75  &21     &   38     &   25   &28  \\ 
$\mathbb{A}_{16}$ &$N(1.7,1.7)/\mathrm{Gamma}(1.7,1)$                    & 84   &  75  &29     &   38     &   28   &27  \\ 
$\mathbb{A}_{17}$ &$N(0,1)/\mathrm{Cauchy}(0,0.7)$                       & 83   &  79  &7      &   26     &   9    &9   \\ 
$\mathbb{A}_{18}$ &$U(0,1)/\mathrm{Mason-Schuenemeyer}(20,0.1)$          & 78   &  75  &5      &   11     &   7    &6   \\
\\
\hline
Mean              &                                                      & 78   &  76  &47     &   57      &  47   &46 \\
\hline

\end{tabular}
\end{center}
}
\vspace{0.5cm}
\noindent
{\sf Table 2}. Empirical power $(\%)$ of selected two-sample tests for $\lambda_N=0.5$, $m=n=100$, and $\alpha = 0.05$. For $M_N$,  $D(N)=127$.\\

\noindent
{\sf 6. Comments on a multivariate extension}\\

Consider now the situation when $\bf{X}_1,...,\bf{X}_m$ and $\bf{Y}_1,...,\bf{Y}_n$ are two independent random samples of  vectors in $\mathbb{R}^r, \;r \geq 1,$ with continuous cumulative distribution functions $F$ and $G$, respectively. The null hypothesis is that $F({\bf t})=G({\bf t})$ for every ${\bf t} \in \mathbb{R}^r$. The alternative covers the remaining cases. 

The problem has numerous applications and has been studied extensively for several decades. The literature on the multivariate two-sample problem is extensive and continues to grow rapidly. In recent years, applications of multivariate two-sample tests in machine learning have stimulated further research in this area.

One approach to the multivariate problem is projection averaging. The one-dimensional procedures discussed above could be useful in this approach. A more direct approach is to generalize the one-dimensional criteria. We briefly discuss this second approach below.

The classical two-sample Kolmogorov-Smirnov statistic  has the form 
$$
S_{N}= \zeta_N \sup_{{\bf t} \in {\mathbb R}^r} \big|F_m({\bf t})-G_n({\bf t})\big|,\;\;\mbox{where}\;\;\zeta_N=\sqrt{\frac{mn}{m+n}}.
$$
Here $F_m({\bf t})$ and $G_n({\bf t})$ are the empirical cdf's for the two multivariate samples.

It is known that in the case $r >1$ the statistic $S_N$ is not distribution free. Bickel (1969) applied the permutation principle to address this limitation of $S_N$
and proved the consistency of the permutation version. Romano (1989), Præstgaard (1995), and van der Vaart and Wellner (1996) extended Bickel’s results to empirical processes indexed by more general classes of functions than the class of orthant indicators used in $S_N$. The paper by Puritz et al. (2023) discusses some implementations of the multivariate Kolmogorov-Smirnov test and elaborates the Fasano-Franceschini (1987) variant.

We propose a different generalization of $S_N$ based on weighted variants of the statistic. As a first step, we consider the following multivariate extension of (3).
$$
\sup_{{\bf t} \in \mathbb{R}^r :\; \epsilon_1 \leq H_N({\bf t}) \leq \epsilon_2} \frac{\zeta_N  \big|F_m({\bf t}) -G_n({\bf t})\big|}{w(H_N({\bf t}))}, \;\;\;\mbox{where}\;\;0 < \epsilon_1 < \epsilon_2 < 1.  
\eqno(9)
$$
Here
$$
H_N({\bf t})=\lambda_N F_m({\bf t}) + (1-\lambda_N)G_n({\bf t}),\;\;\lambda_N=\frac{m}{m+n},\;\;w(u)= \sqrt{u(1-u)},\;\;u \in [0,1].
$$
The statistic $M_N$ could  be generalized analogously. Asymptotic results on two-sample empirical and permutation processes and related derivations for $S_N$, collected in Chapter 3.7 of van der Vaart and Wellner (1996), can be  extended to cover (9).  

Given the computational cost, we consider implementing (9) in relatively low dimensions. In the multivariate setting, a similar but more flexible generalization of 
$M_N$ that allows us to use fewer evaluation points may be more useful than (9). We believe that the proposed weighted multivariate tests may be sensitive to differences between the distributions in their tails, dependence structures, and patterns of multimodality. In such settings, they may substantially outperform $S_N$. Ding et al. (2026) recently identified challenges of this kind.

One could also extend (9) by allowing the bounds to depend on $N$, with $\epsilon_1(N) \to 0$ and $\epsilon_2(N) \to 1$, as $N \to \infty$,  or can consider slightly lighter weight than $w(u)$. It would also be interesting to determine whether, for $r > 1$, the supremum can be taken
over the full set $\{{\bf t} : 0 < H_N({\bf t}) < 1\}$. Questions of this kind have been studied extensively in the multivariate one-sample
setting. For an illustration and representative references, see Einmahl (1996). To the best of our knowledge, these questions have not yet been considered in the
multivariate two-sample setting. In Ćmiel et al. (2020), we studied several weighted one-sample Kolmogorov–Smirnov
statistics on $\mathbb{R}$. In this case, the corresponding weighted variant with the supremum over $[\epsilon_1(N),\epsilon_2(N)]$ dominated the competing procedures in terms of empirical power and efficiency. Whether this advantage carries over to the multivariate two-sample problem is unclear.\\

\noindent
{\sf Acknowledgements}. The author is very grateful to Tadeusz Inglot for reading a preliminary version of the manuscript and for making several useful comments that helped improve the presentation. The author also thanks Bogdan Ćmiel for running the simulations used to estimate the powers reported in Tables 1 and 2 and for preparing Figure 1.\\

\noindent
{\sf Declaration of generative AI use}. During the preparation of this work,  Chat GPT-6.2 Astra was used for language refinement.\\

\noindent
{\sf References }

\begin{description}
\item Anderson, G. (1994). Simple tests of distributional form. {\it Journal of Econometrics} {\bf 62}, 265–276.
\item Anderson, T. W. (1962). On the distribution of the two-sample Cram\'er-von Mises criterion. {\it Annals of Mathematical Statistics} {\bf 33}, 1148-1159.
\item Behnen, K. (1981). Nichtparametrische Statistik: Zweistichproben Rangtests. {\it Zeitschrift f\"{u}r Angewandte Mathematik und Mechanik} {\bf 61}, T203-T212.
\item Behnen, K., Neuhaus, G. (1983). Galton's test as a linear rank test with estimated scores and its local asymptotic efficiency. {\it Annals of Statistics} {\bf 11}, 588-599.
\item Bickel, P. J. (1969). A distribution free version of the Smirnov two sample test in the $p$-variate case. {\it Annals of Mathematical Statistics} {\bf 40}, 1-23.
\item B\"{u}ning, H. (2001). Kolmogorov-Smirnov and Cram\'er-von Mises type two-sample tests with various weight functions. {\it Communications in  Statistics-Simulations and Computation} {\bf 30}, 847-865.
\item B\"{u}ning, H. (2002). Robustness and power of modified Lepage, Kolmogorov-Smirnov and Cram\'er-von Mises two-sample tests. {\it Journal of Applied Statistics} {\bf 29}, 907-924.
\item Canner, P. L. (1975). A simulation study of one- and two-sample Kolmogorov-Smirnov statistics with a particular weight function. {\it Journal of the American Statistical Association} {\bf 70}, 209-211.
\item Chung, E.,  Romano, J. P. (2016). Asymptotically valid and exact permutation tests based on two-sample U-statistics. {\it Journal of Statistical Planning and Inference} {\bf 168}, 97-105.
\item Ćmiel, B., Inglot, T., Ledwina, T. (2020). Intermediate efficiency of some weighted goodness-of-fit statistics. {\it Journal of Nonparametric Statistics} {\bf 32}, 667-703. 
\item Ćmiel, B.,  Ledwina, T. (2026). Diagnostic tools for exploring differences in distributional properties between two samples: nonparametric approach. In: {\it Asymptotic and Methodological Statistics: Festschrift in Honor of Marie Hu\v{s}kov\'a} (pp. 357-380). Cham: Springer Nature Switzerland. {\it arXiv:2503.01671v1 [stat.ME]}.
\item Ding, Z., Grunwald, C., Ickstadt, K., Kr\"{o}ninger, K., La Cagnina, S. (2026). Two-sample testing for Monte Carlo evaluation in particle physics: Challenges and opportunities. In {\it The ICML 2026 Workshop on Hypothesis Testing}.
\item Doksum, K. A.,  Sievers, G. L. (1976). Plotting with confidence: Graphical comparisons of two populations. {\it Biometrika} {\bf 63}, 421-434.
\item Einmahl, J. H. (1996). Extension to higher dimensions of the Jaeschke-Eicker result on the standardized empirical process. {\it Communications in Statistics-Theory and Methods} {\bf 25}, 813-822.
\item Fan, J. (1996). Test of significance based on wavelet thresholding and Neyman's truncation. {\it Journal of the American Statistical Association} {\bf 91}, 674-688.
\item Fasano, G.,  Franceschini, A. (1987). A multidimensional version of the Kolmogorov-Smirnov test. {\it  Monthly
Notices of the Royal Astronomical Society} {\bf 225}, 155–170.
\item Finner, H.,  Gontscharuk, V. (2018). Two-sample Kolmogorov–Smirnov-type tests revisited: old and new tests in terms of local levels. {\it Annals of Statistics} {\bf 46}, 3014-3037.
\item Gretton, A.,  Borgwardt, K. M., Rasch, M. J., Sch\"{o}lkopf, B.,  Smola, A. (2012). A kernel two-sample test. {\it Journal of Machine Learning Research} {\bf 13}, 723–773.
\item Halpern, J. (1982). Maximally selected chi square statistics for small samples. {\it Biometrics} {\bf 38}, 1017-1023.
\item Huang, S.,  Song, X. (2026). STRAP: Smooth tests for multivariate homogeneity using random projections. {\it Journal of Business $\&$ Economic Statistics} (accepted).
\item Inglot, T., Ledwina, T.,  Ćmiel, B. (2019). Intermediate efficiency in nonparametric testing problems with an application to some weighted statistics. {\it  ESAIM: PS} {\bf 23},  697-738. {\it arXiv:1806.02020}.
\item Janic-Wr\'oblewska, A.,  Ledwina, T. (2000). Data driven rank test for two-sample problem. {\it Scandinavian Journal of Statistics} {\bf 27}, 281-297.
\item Kim, I., Balakrishnan, S.,  Wasserman, L. (2020). Robust multivariate nonparametric tests via projection averaging. {\it Annals of Statistics} {\bf 48}, 3417-3441.
\item Lausen, B.,  Schumacher, M. (1992). Maximally selected rank statistics. {\it Biometrics} {\bf 48}, 73-85.
\item Ledwina, T.,  Wyłupek, G. (2012a). Nonparametric tests for stochastic ordering. {\it TEST} {\bf 21}, 730-756.
\item Ledwina, T., Wyłupek, G. (2012b). Two-sample test against one-sided alternatives. {\it Scandinavian Journal of Statistics} {\bf 39}, 358-381.
\item Ledwina, T., Wyłupek, G. (2013). Tests for first-order stochastic dominance. {\it IM PAN  Preprint No. 746}.
\item Ledwina, T., Zagdański, A. (2024). ODC and ROC curves, comparison curves and stochastic dominance. {\it International Statistical Review} {\bf 92}, 431–454.
\item Mantel, N. (1968). 254. Note: Kolmogorov-Smirnov tests and Rényi's modification. {\it Biometrics} {\bf 24}, 1018-1023.
\item Mascialino, B., Pfeiffer, A., Pia, M. G., Ribon, A., Viarengo, P. (2006). New developments of the goodness-of-fit statistical toolkit. {\it IEEE Transactions on Nuclear Science }{\bf 53}, 3834–3841. CERN-OPEN-2006-051.
\item Mason, D. M., Schuenemeyer, J. H. (1983).  A modified Kolmogorov-Smirnov test sensitive to tail alternatives. {\it Annals of Statistics} {\bf 11}, 933-946.
\item Miller, R.,  Siegmund, D. (1982). Maximally selected chi square statistics. {\it Biometrics} {\bf 38}, 1011-1016.
\item Niederhausen, H. (1981). Sheffer polynomials for computing exact Kolmogorov-Smirnov and Rényi type distributions. {\it Annals of Statistics} {\bf 9}, 923-944.
\item Pettitt, A. N. (1976). A two-sample Anderson-Darling rank statistic. {\it Biometrika} {\bf 63}, 161-168.
\item Præstgaard, J. T. (1995). Permutation and bootstrap Kolmogorov-Smirnov tests for the equality of two distributions. {\it Scandinavian Journal of Statistics} {\bf 22}, 305-322.
\item  Puritz, C.,  Ness-Cohn, E.,  Braun, R. (2023). fasano.franceschini.test: An implementation of a multivariate KS test in R. {\it The R Journal}  {\bf 15}, 159-171.
\item Ramdas, A., García Trillos, N.,  Cuturi, M. (2017). On Wasserstein two-sample testing and related families of nonparametric tests. {\it Entropy} {\bf 19}(2), 47.
\item Romano, J. (1989). Bootstrap and randomization tests of some nonparametric hypotheses. {\it  Annals of Statistics} {\bf 17}, 141-159.
\item Shi, H., He, D.,  Xu, K. (2026). A fully distribution-free and consistent two-sample test based on projection averaging. {\it TEST} {\bf 35}, 782-815. 
\item Tran, B. T.,  Schreuder, N. (2026). Minimax-optimal two-sample test with sliced Wasserstein. In
E. Khan, Y. Li, A. Solin, and A. Ramdas, editors, {\it Proceedings of The 29th International Conference on Artificial Intelligence and Statistics}, volume 300 of {Proceedings of Machine Learning Research}, pages 1927–1935. PMLR.% 02–05 May 2026.
\item van der Vaart, A., Wellner, J. (1996). {\it Weak Convergence and Empirical Processes: With Applications to Statistics}, Springer, New York.
\item Wyłupek, G. (2010). Data-driven $k$-sample tests. {\it Technometrics} {\bf 52}, 107-123. \\
\end{description}

\begin{center}
{\large Supplementary information}\\

\vspace{0.5cm}

{\sf Minimizing the Kullback–Leibler divergence over the null model}\\
\end{center}

Let $H$ denote the common population cdf under the null hypothesis, and fix distinct cdfs $F$ and $G$ under the alternative. Assume further that $H$, $F$, and $G$ are absolutely continuous with respect to Lebesgue measure $\mu$ on ${\mathbb R}$, and let $h$, $f$, and $g$ denote their respective densities. Let $p_N$ and $q_N$ denote the joint densities of the observations under the null and alternative models, respectively. They are given by
$$
p_N(x_1,...,x_m,y_1,...,y_n)=\prod_{i=1}^m h(x_i) \prod_{j=1}^n h(y_j),\;\;\;
q_N(x_1,...,x_m,y_1,...,y_n)=\prod_{i=1}^m f(x_i) \prod_{j=1}^n g(y_j).
$$ 
Let $K(q_N,p_N)$ denote the Kullback–Leibler divergence of the joint law with density $q_N$ relative to the joint law with density $p_N$. Then
$$
K(q_N,p_N)=N\big[\lambda_N K(f,h) + (1-\lambda_N)K(g,h)\big].
$$
Expanding the two divergences gives
$$
\lambda_N K(f,h) + (1-\lambda_N)K(g,h)=
$$
$$
\lambda_N \int f \log f\; d\mu+ (1-\lambda_N) \int g \log g\; d\mu- \int [\lambda_N f + (1-\lambda_N)g] \log h\; d\mu \geq 
\eqno(10)
$$
$$
\lambda_N \int f \log f\;d\mu + (1-\lambda_N) \int g \log g\;d\mu - \int [\lambda_Nf + (1-\lambda_N)g] \log [\lambda_Nf+(1-\lambda_N)g]\;d\mu =
$$
$$
\lambda_N K(f, \lambda_Nf + (1-\lambda_N)g) + (1-\lambda_N) K(g,\lambda_Nf + (1-\lambda_N)g).
$$
Equality in (10) holds only if $h=\lambda_Nf + (1-\lambda_N)g$ almost everywhere with respect to $\mu$. The
minimizing cdf is therefore $H=\lambda_N F + (1-\lambda_N) G$.\\

\end{document}